\documentclass[11pt]{article}
\usepackage{amsmath,amssymb,amsthm,amsxtra,overpic,bbm,bm,epsfig,ulem,color,multirow}
\usepackage{braket}

\begin{document}

\begin{center}
{\Large Scalar-assisted low-scale leptogenesis in the gauged $U(1)_{L_\mu-L_\tau}$ model}
\end{center}

\vspace{0.05cm}

\begin{center}
{\bf Yan Shao, \bf Zhen-hua Zhao\footnote{Corresponding author: zhaozhenhua@lnnu.edu.cn}} \\
{ $^1$ School of Physics and Electronic Technology, Liaoning Normal University, Dalian 116029, China \\
$^2$ Center for Theoretical and Experimental High Energy Physics, \\ Liaoning Normal University, Dalian 116029, China }
\end{center}

\vspace{0.2cm}

\begin{abstract}
The gauged $U(1)_{L_\mu-L_\tau}$ symmetry provides an attractive framework for understanding the observed pattern of neutrino masses and mixing. In the type-I seesaw realization of this symmetry, the scalar fields responsible for its spontaneous breaking contribute to the generation of the Majorana mass matrix of the right-handed neutrinos (RHNs) through their nonzero vacuum expectation values. Interestingly, the same Yukawa interactions that generate these mass terms also open up additional RHN decay channels and provide new sources of CP violation at the one-loop level. In this work, we investigate scalar-assisted thermal leptogenesis at the TeV scale in this framework. In the minimal model, successful leptogenesis still needs a nearly degenerate pair of RHNs. This motivates us to consider the more general model, in which the two symmetry-breaking scalars exhibit distinct coupling structures to the RHNs. We show that either of their CP-even components can lead to successful leptogenesis without requiring a highly degenerate RHN mass spectrum.
\end{abstract}

\newpage

\section{Introduction}

The Standard Model (SM) of particle physics has achieved remarkable successes in describing most of the experimental observations. Nevertheless, it fails to account for two fundamental phenomena: the origin of neutrino masses and the observed baryon-antibaryon asymmetry of the Universe (BAU). On the one hand, neutrino oscillation experiments have established that neutrinos are massive and mixed states \cite{xing}, in clear contradiction with the SM prediction of massless neutrinos. On the other hand, cosmological observations indicate a tiny but non-vanishing excess of baryons over antibaryons, quantified by \cite{planck}
\begin{eqnarray}
Y^{}_{\rm B} \equiv \frac{n^{}_{\rm B}-n^{}_{\rm \bar B}}{s} \simeq (8.69 \pm 0.04) \times 10^{-11} \;,
\label{1.1}
\end{eqnarray}
where $n^{}_{\rm B}$ ($n^{}_{\rm \bar B}$) denotes the baryon (antibaryon) number density and $s$ is the entropy density.

A particularly appealing framework that can address both the neutrino mass and BAU puzzles is the type-I seesaw model \cite{seesaw1}-\cite{seesaw5}, which extends the SM by introducing heavy right-handed neutrinos (RHNs) $N^{}_I$ ($I=1, 2, 3$). The Yukawa interactions between left- and right-handed neutrinos generate a Dirac mass matrix $M^{}_{\rm D} = Y^{}_{\nu} v$, where $Y^{}_{\nu}$ is the neutrino Yukawa coupling matrix and $v = 174~{\rm GeV}$ is the Higgs vacuum expectation value (VEV). The RHNs also possess a Majorana mass matrix $M^{}_{\rm R}$. Under the seesaw condition $M^{}_{\rm R} \gg M^{}_{\rm D}$, the effective light-neutrino mass matrix is given by
\begin{eqnarray}
M^{}_{\nu} = - M^{}_{\rm D} M^{-1}_{\rm R} M^{T}_{\rm D} \;.
\label{1.2}
\end{eqnarray}
In this framework, the smallness of light neutrino masses follows naturally from the large Majorana masses of the RHNs. Moreover, the same setup provides an elegant mechanism for generating the BAU via leptogenesis \cite{leptogenesis}-\cite{Lreview4}.

Among the various flavor symmetries considered for understanding the observed pattern of neutrino masses and mixing, the $U(1)_{L_\mu-L_\tau}$ symmetry has attracted considerable attention~\cite{Choubey2005,Heeck2011}. Under this symmetry, the second- and third-generation leptons carry opposite charges of $+1$ and $-1$, respectively, while all the other SM particles are neutral. An appealing feature of this symmetry is that the difference between the muon and tau lepton numbers can be gauged without introducing additional fermions for anomaly cancellation~\cite{He1991a}-\cite{Foot1994}. In the neutrino sector, the minimal gauged $U(1)_{L_\mu-L_\tau}$ model is particularly attractive for its predictive power regarding the absolute neutrino mass scale and the CP phases~\cite{Araki2012}-\cite{Ibe2025}. In its type-I seesaw realization, the gauge symmetry together with the minimal scalar content leads to a diagonal Dirac neutrino mass matrix and two texture zeros in the Majorana RHN mass matrix. As a consequence, the absolute neutrino mass scale as well as the Dirac and Majorana CP phases can be determined from the neutrino mixing angles and mass-squared differences~\cite{Asai2017}.

The possibility of breaking the $U(1)_{L_\mu-L_\tau}$ gauge symmetry at low energy scales is also well motivated by phenomenological considerations. For instance, the contribution of the $Z^\prime$ gauge boson associated with this symmetry to the anomalous magnetic moment of the muon has been extensively studied~\cite{Heeck2011,Alt2014}. The phenomenological implications of this gauge symmetry have also been explored in connection with dark matter~\cite{Plestid2016,Alt2016}, cosmology~\cite{Escudero2019} and collider searches for the $Z^\prime$ boson~\cite{Hou2019a,Hou2019b}. In the type-I seesaw realization of this model, the VEVs of the symmetry-breaking scalars contribute to the Majorana RHN mass matrix~\cite{Borah2021,Eijima2023}. This naturally raises the question of whether successful leptogenesis can also be achieved at low energy scales in this framework. Indeed, the implications of the $L_\mu-L_\tau$ symmetry for leptogenesis have been investigated in a variety of scenarios~\cite{Ota2006}-\cite{Wada2024}. However, when the RHN masses are hierarchical, successful conventional thermal leptogenesis generally requires the lightest RHN mass to be above ${\cal O}(10^9)$ GeV~\cite{DI}.

One of the most widely studied scenarios for low-scale leptogenesis is resonant leptogenesis~\cite{resonant1,resonant2}, in which the CP asymmetries in RHN decays can be resonantly enhanced when the mass splitting between two RHNs is comparable to their decay widths. In the minimal gauged $U(1)_{L_\mu-L_\tau}$ model, successful thermal leptogenesis has been found to need a high RHN mass scale even when resonant enhancement is taken into account~\cite{Granelli2023}. On the other hand, successful resonant leptogenesis at the TeV scale has been realized in the more general gauged $U(1)_{L_\mu-L_\tau}$ model with two symmetry-breaking scalar fields~\cite{Borah2021}. However, the high degree of mass degeneracy between two RHNs required for resonant enhancement is not guaranteed by the gauge symmetry and may require fine-tuning of the parameters of the Majorana RHN mass matrix.

Interestingly, we note that the spontaneous breaking of the $U(1)_{L_\mu-L_\tau}$ gauge symmetry itself provides a natural framework for scalar-assisted low-scale leptogenesis. A simple realization of this mechanism involves an SM singlet scalar $S$ coupled to the RHNs through interactions of the form $S N_I N_J$~\cite{LeDall:2014too}-\cite{Spalding2026}. These interactions open up additional decay channels $N_I\to N_J S$ (for $I\neq J$), which can affect the evolution of the RHN abundances. They also give rise to additional contributions to the CP asymmetries in the decays of RHNs through the one-loop vertex and self-energy corrections. As a result, successful leptogenesis can be achieved even with TeV-scale RHNs without the need for a highly degenerate mass spectrum~\cite{LeDall:2014too,Alanne:2018brf}. An attractive feature of this mechanism is that the scalar $S$ can naturally arise in many well-motivated extensions of the SM. Scalar-assisted leptogenesis has been studied in connection with spontaneous CP violation~\cite{Barreiros:2022fpi,Camara2026}, light scalars with flavor-dependent couplings~\cite{Abe:2021mfy}, dark matter~\cite{Ghosh:2024mpz} and gravitational waves from a first-order phase transition~\cite{Liu2025}. In particular, it has recently been shown that the flavon fields naturally present in flavor-symmetry models of neutrino masses and mixing can both contribute to the Majorana RHN mass matrix and facilitate low-scale leptogenesis~\cite{Shao2026Flavon,Shao:2026oij}. In the gauged $U(1)_{L_\mu-L_\tau}$ model, the symmetry-breaking scalars generate the otherwise forbidden entries of the Majorana RHN mass matrix through their nonzero VEVs. The same Yukawa interactions responsible for generating these mass terms also allow the CP-even components of the scalar fields to play the role of $S$.

In this work, we investigate the possibility of realizing scalar-assisted thermal leptogenesis at the TeV scale in the gauged $U(1)_{L_\mu-L_\tau}$ model.\footnote{The contributions of the symmetry-breaking scalars to the CP asymmetries in RHN decays have also been considered in the context of nonthermal leptogenesis in Ref.~\cite{Eijima2023}.} We first consider the minimal model with a single SM singlet scalar $\sigma$ of charge $+1$. Of particular interest is whether the additional contributions from the CP-even component of $\sigma$ can lead to successful leptogenesis at the TeV scale while retaining the predictive power of the minimal model in the neutrino sector. We find that successful thermal leptogenesis can be achieved even away from the resonant regime, although a nearly degenerate pair of heavier RHNs is still needed within the parameter space explored.

This motivates us to consider the more general gauged $U(1)_{L_\mu-L_\tau}$ model with two SM singlet scalar fields $\sigma_1$ and $\sigma_2$ carrying charges of $+1$ and $+2$, respectively~\cite{Borah2020,Borah2021,Eijima2023}. The presence of $\sigma_2$ lifts the two texture zeros of the Majorana RHN mass matrix and thereby allows for a general light-neutrino mass matrix, making the model more viable in accommodating the observed neutrino masses and mixing~\cite{Borah2021}. An appealing feature of this model is that the gauge symmetry still enforces diagonal charged-lepton and Dirac neutrino mass matrices. Consequently, the observed lepton flavor mixing originates entirely from the Majorana RHN mass matrix~\cite{Borah2020}. Furthermore, since $\sigma_1$ and $\sigma_2$ generate different entries of this matrix, their CP-even components $S_1$ and $S_2$ exhibit distinct coupling structures to the RHNs. We investigate the contributions of $S_1$ and $S_2$ to leptogenesis separately, with particular emphasis on whether either of them can account for the observed BAU without requiring a highly degenerate RHN mass spectrum. In our numerical analysis, we take into account flavor effects and the relevant scalar-induced processes in the Boltzmann equations and identify the parameter regions consistent with the theoretical and experimental constraints on the scalar sector.

The remainder of this paper is organized as follows. In Section 2, we introduce the minimal gauged $U(1)_{L_\mu-L_\tau}$ model and investigate the implications of its symmetry-breaking scalar for low-scale leptogenesis. In Section 3, we extend our analysis to the more general gauged $U(1)_{L_\mu-L_\tau}$ model and study separately the contributions of the two symmetry-breaking scalars to leptogenesis. Finally, a summary of our main results is given in Section 4.

\section{Leptogenesis in the minimal gauged $U(1)_{L_\mu-L_\tau}$ model}

In this section, we study scalar-assisted low-scale leptogenesis in the minimal gauged $U(1)_{L_\mu-L_\tau}$ model. In particular, we investigate how the neutrino mass structure of this model affects the viability of leptogenesis at the TeV scale.

\subsection{The model}

In the minimal gauged $U(1)_{L_\mu-L_\tau}$ model~\cite{Heeck2011,Asai2017,Granelli2023}, the second- and third-generation leptons carry charges of $+1$ and $-1$, respectively, while the first-generation leptons, all the quarks and the SM Higgs doublet $H$ are neutral under this gauge symmetry. The three RHNs $N_e$, $N_\mu$ and $N_\tau$ are assigned charges of $0$, $+1$ and $-1$, respectively. In addition, an SM singlet scalar field $\sigma$ carrying a $U(1)_{L_\mu-L_\tau}$ charge of $+1$ is introduced to spontaneously break the gauge symmetry and generate the mass of the corresponding gauge boson $Z^\prime$. With these charge assignments, the relevant neutrino Yukawa interactions and Majorana mass terms are given by
\begin{align}
-\mathcal{L}_\nu={}&
\sum_{\alpha=e,\mu,\tau}y_\alpha\overline{L}_\alpha\widetilde{H}N_\alpha
+\frac{1}{2}M_{ee}\overline{N_e^c}N_e
+M_{\mu\tau}\overline{N_\mu^c}N_\tau
\nonumber\\
&+h_{e\mu}\sigma^*\overline{N_e^c}N_\mu
+h_{e\tau}\sigma\overline{N_e^c}N_\tau
+\mathrm{h.c.},
\label{2.1}
\end{align}
where $L_\alpha$ denotes the left-handed lepton doublet of flavor $\alpha$ ($\alpha=e,\mu,\tau$) and $\widetilde{H}={\rm i}\tau_2 H^*$ with $\tau_2$ being the second Pauli matrix. After the spontaneous breaking of the $U(1)_{L_\mu-L_\tau}$ gauge symmetry, the scalar field $\sigma$ can be expanded around its VEV $v_\sigma$ as
\begin{equation}
\sigma=v_\sigma+\frac{S+iG}{\sqrt{2}},
\label{2.2}
\end{equation}
where $S$ and $G$ denote the CP-even scalar component and the would-be Goldstone boson absorbed by $Z^\prime$, respectively. After electroweak symmetry breaking, the Dirac neutrino mass matrix and the Majorana RHN mass matrix are given by
\begin{equation}
M_{\rm D}=v\begin{pmatrix}
y_e&0&0\\
0&y_\mu&0\\
0&0&y_\tau
\end{pmatrix},\qquad
M_{\rm R}=\begin{pmatrix}
M_{ee}&h_{e\mu}v_\sigma&h_{e\tau}v_\sigma\\
h_{e\mu}v_\sigma&0&M_{\mu\tau}\\
h_{e\tau}v_\sigma&M_{\mu\tau}&0
\end{pmatrix}.
\label{2.3}
\end{equation}
A distinctive feature of the minimal gauged $U(1)_{L_\mu-L_\tau}$ model is that $M_{\rm D}$ is diagonal and $M_{\rm R}$ has two texture zeros in its $(\mu,\mu)$ and $(\tau,\tau)$ entries. It then follows from the seesaw relation in Eq.~\eqref{1.2} that the effective light-neutrino mass matrix $M_\nu$ possesses a two-zero minor structure~\cite{Araki2012,Asai2017}, i.e.,
\begin{equation}
(M_\nu^{-1})_{\mu\mu}=\sum_{i=1}^3\frac{(U_{\mu i}^*)^2}{m_i}=0\;,\qquad
(M_\nu^{-1})_{\tau\tau}=\sum_{i=1}^3\frac{(U_{\tau i}^*)^2}{m_i}=0\;,
\label{2.4}
\end{equation}
where $m_i$ (for $i=1,2,3$) denote the three light-neutrino masses and $U$ is the Pontecorvo-Maki-Nakagawa-Sakata (PMNS) matrix satisfying $U^\dagger M_\nu U^*={\rm diag}(m_1,m_2,m_3)$. Here the PMNS matrix is parametrized as $U=U_0{\rm diag}(1,e^{{\rm i}\rho/2},e^{{\rm i}\sigma/2})$, where $U_0$ takes the standard form in terms of the three neutrino mixing angles and the Dirac CP phase $\delta$. Remarkably, the above two complex equations allow the absolute neutrino mass scale as well as the Dirac CP phase $\delta$ and the two Majorana CP phases $\rho$ and $\sigma$ to be determined from the three neutrino mixing angles and two neutrino mass-squared differences~\cite{Asai2017,Asai2019,Granelli2023}. \footnote{For a recent study of the radiative corrections to the two-zero minor structure in the minimal gauged $U(1)_{L_\mu-L_\tau}$ model, see Ref.~\cite{Ibe2026}.}

In the following numerical calculations, we consider the normal ordering (NO) of the light-neutrino masses, as favored by the recent JUNO results combined with long-baseline accelerator neutrino data~\cite{JUNO2026}. The neutrino oscillation parameters are taken from the global fit by the NuFIT group (NuFIT 6.1 including the Super-Kamiokande atmospheric neutrino data)~\cite{global1,NuFIT61}. As pointed out in Refs.~\cite{Asai2017,Granelli2023}, the predicted light-neutrino masses are particularly sensitive to the atmospheric mixing angle $\theta_{23}$ and increase significantly as $\theta_{23}$ approaches $45^\circ$. For the best-fit value $\theta_{23}=43.29^\circ$, the lightest neutrino mass is predicted to be $m_1\simeq0.124~{\rm eV}$. The sum of neutrino masses is constrained by cosmological observations, with the upper bound ranging from about $0.1$ eV to $0.5$ eV at the $95\%$ confidence level depending on the adopted cosmological model and data sets~\cite{Granelli2023,Ibe2025}. To illustrate the dependence of the leptogenesis results on $\theta_{23}$, three representative sets of neutrino parameters are considered, as summarized in Table~\ref{table1}. For Sets I and III, $\theta_{23}$ is taken to be its lower and upper $3\sigma$ limits, respectively, while for Set II it is taken to be $42.88^\circ$, close to its best-fit value and corresponding to $m_1\simeq0.1~{\rm eV}$. The other two mixing angles and the two neutrino mass-squared differences are fixed at their best-fit values. For each set of neutrino parameters, there exist two solutions for the CP phases related by $(\delta,\rho,\sigma)\to(2\pi-\delta,2\pi-\rho,2\pi-\sigma)$. Since the values of $\delta$ for the second solutions given in parentheses in Table~\ref{table1} lie outside the $3\sigma$ allowed range of $[125^\circ,365^\circ]$, only the first solutions are considered in the following leptogenesis calculations. Also given in Table~\ref{table1} are the predictions for the effective Majorana neutrino mass $m_{\beta\beta}$ relevant for neutrinoless double-beta ($0\nu\beta\beta$) decay~\cite{Asai2017,Granelli2023},
\begin{equation}
m_{\beta\beta}=\left|\sum_{i=1}^{3}m_iU_{ei}^2\right|=\left|m_1c_{12}^2c_{13}^2+m_2s_{12}^2c_{13}^2e^{{\rm i}\rho}+m_3s_{13}^2e^{{\rm i}(\sigma-2\delta)}\right|\;,
\label{eq:mbb}
\end{equation}
where $c_{ij}\equiv\cos\theta_{ij}$ and $s_{ij}\equiv\sin\theta_{ij}$. The KamLAND-Zen experiment has placed an upper bound of $m_{\beta\beta}<(28$--$122)~{\rm meV}$ at $90\%$ C.L., depending on the nuclear matrix elements adopted~\cite{KamLANDZen2025}.

\begin{table*}[t]
\centering
\caption{Three representative sets of light-neutrino parameters for NO and the corresponding predictions for $m_{\beta\beta}$. The values in parentheses correspond to the second solutions for the three CP phases.}
\label{table1}
\setlength{\tabcolsep}{3pt}
\begin{tabular}{c|ccccccc}
\hline\hline
\multicolumn{8}{c}{$\theta_{12}=33.76^\circ,\quad \theta_{13}=8.62^\circ,\quad \Delta m_{21}^2=7.537\times10^{-5}~{\rm eV}^2,\quad \Delta m_{31}^2=2.511\times10^{-3}~{\rm eV}^2$}\\
\hline
 & $\theta_{23}$ & $m_1$ (eV) & $\sum_i m_i$ (eV) & $m_{\beta\beta}$ (eV) & $\delta$ & $\rho$ & $\sigma$\\
\hline
Set I & $41.27^\circ$ & 0.056 & 0.189 & 0.043 & $290.52^\circ$ ($69.48^\circ$) & $90.54^\circ$ ($269.46^\circ$) & $246.15^\circ$ ($113.85^\circ$)\\
Set II & $42.88^\circ$ & 0.100 & 0.312 & 0.090 & $281.56^\circ$ ($78.44^\circ$) & $57.30^\circ$ ($302.70^\circ$) & $220.42^\circ$ ($139.58^\circ$)\\
Set III & $49.86^\circ$ & 0.043 & 0.152 & 0.029 & $243.00^\circ$ ($117.00^\circ$) & $251.55^\circ$ ($108.45^\circ$) & $98.31^\circ$ ($261.69^\circ$)\\
\hline\hline
\end{tabular}
\end{table*}

With the light-neutrino parameters given in Table~\ref{table1}, the Majorana RHN mass matrix $M_{\rm R}$ can be reconstructed through the seesaw relation once the three Dirac neutrino Yukawa couplings are specified. Following Ref.~\cite{Granelli2023}, these couplings, whose phases can be absorbed by appropriate rephasings of the lepton fields, are parametrized as
\begin{equation}
(y_e,y_\mu,y_\tau)
=y(\cos\theta,\sin\theta\cos\phi,\sin\theta\sin\phi),
\label{2.5}
\end{equation}
where $y$ denotes the overall magnitude of the Dirac neutrino Yukawa couplings, while $\theta$ and $\phi$ determine their relative magnitudes, with $0\leq\theta,\phi\leq\pi/2$. The Majorana RHN mass matrix is then given by
\begin{equation}
M_{\rm R}=-M_{\rm D}^T U^*
\operatorname{diag}\left(\frac{1}{m_1},\frac{1}{m_2},\frac{1}{m_3}\right)
U^\dagger M_{\rm D}.
\label{2.6}
\end{equation}
For the subsequent leptogenesis calculations, it is convenient to work in the RHN mass basis. The Majorana RHN mass matrix is diagonalized by a unitary matrix $V$ as
\begin{equation}
V^T M_{\rm R}V=\operatorname{diag}(M_1,M_2,M_3),
\label{2.7}
\end{equation}
where $M_I$ ($I=1,2,3$) denote the physical RHN masses, ordered as $M_1\leq M_2\leq M_3$. Correspondingly, the Dirac neutrino mass matrix is transformed into
\begin{equation}
M_{\rm D}'=M_{\rm D}V,
\label{2.8}
\end{equation}
with the corresponding Dirac neutrino Yukawa coupling matrix given by $Y_\nu'=M_{\rm D}'/v$. For simplicity, the prime on $Y_\nu'$ will be omitted in the following discussions.

\begin{figure*}
\centering
\includegraphics[width=6.5in]{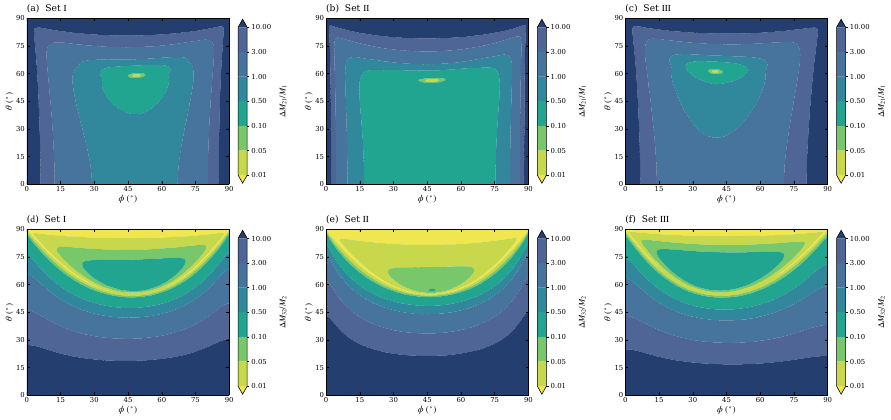}
\caption{ For Sets I, II and III of neutrino parameters given in Table~\ref{table1}, the values of $\Delta M^{}_{21}/M^{}_1$ (upper panels) and $\Delta M^{}_{32}/M^{}_2$ (lower panels) as functions of $\theta$ and $\phi$. }
\label{fig1}
\end{figure*}

It is worthwhile to note that, for a given set of light-neutrino parameters, the Majorana RHN mass matrix in Eq.~\eqref{2.6} is proportional to $y^2$. Consequently, the overall RHN mass scale is controlled by $y$, while the RHN mixing matrix $V$ and the relative mass splittings among the three RHNs are solely determined by $\theta$ and $\phi$. In Figure~\ref{fig1}, the relative mass splittings $\Delta M_{21}/M_1=(M_2-M_1)/M_1$ and $\Delta M_{32}/M_2=(M_3-M_2)/M_2$ are shown as functions of $\theta$ and $\phi$ for the three parameter sets of light-neutrino parameters given in Table~\ref{table1}. As can be seen, for all three sets, the parameter regions in which $N_1$ and $N_2$ are nearly degenerate are limited and concentrated around $\phi=45^\circ$ and $\theta\simeq60^\circ$. In comparison, a near degeneracy between $N_2$ and $N_3$ can be realized in much more extended regions of the $(\theta,\phi)$ plane.

According to Eq.~\eqref{2.1}, the Yukawa interactions of $\sigma$ responsible for generating the $(e,\mu)$ and $(e,\tau)$ entries of the Majorana RHN mass matrix also give rise to the couplings of its CP-even component $S$ to the RHNs. In the RHN mass basis, the coupling matrix $\alpha$ associated with the interactions $\alpha_{IJ}SN_I N_J$ is given by
\begin{equation}
\alpha=\frac{1}{\sqrt{2}}V^T
\begin{pmatrix}
0&h_{e\mu}&h_{e\tau}\\
h_{e\mu}&0&0\\
h_{e\tau}&0&0
\end{pmatrix}V.
\label{2.9}
\end{equation}
It should be emphasized that only part of the Majorana RHN mass matrix originates from the VEV of $\sigma$, while the $M_{ee}$ and $M_{\mu\tau}$ terms are allowed by the gauge symmetry even before its spontaneous breaking. As a result, the above scalar coupling matrix is generally non-diagonal in the RHN mass basis. The nonzero off-diagonal couplings $\alpha_{IJ}$ ($I\neq J$) open up additional decay channels $N_I\to N_J S$ for $M_I>M_J+m_S$ and give rise to additional contributions to the CP asymmetries in RHN decays. For later convenience, the overall magnitude of the scalar Yukawa couplings is parametrized as
$|h|=\sqrt{(|h_{e\mu}|^2+|h_{e\tau}|^2)/2}$.
For a given Majorana RHN mass matrix, the VEV $v_\sigma$ and hence the scalar coupling matrix $\alpha$ are completely determined once $|h|$ is specified.

%%%%%%%%%%%%%%%%%%%%%% FIG 1%%%%%%%%%%%%%%%%%%%%%%
%%%%%%%%%%%%%%%%%%%%%%%%%%%%%%%%%%%%%%%%%%%%%%%%%%

\subsection{Consequences for leptogenesis}

In conventional leptogenesis, the lepton-antilepton asymmetry originates from the difference between the decay rates of $N_I\to L_\alpha H$ and $N_I\to\overline{L}_\alpha\overline{H}$ ($\alpha=e,\mu,\tau$). The corresponding CP asymmetries arise from the interference between the tree-level and one-loop decay amplitudes. In the non-resonant regime, where the RHN mass splittings are much larger than the corresponding decay widths, the conventional contributions to the flavored CP asymmetries are given by~\cite{Lreview3}
\begin{eqnarray}
&& \varepsilon^{0}_{I \alpha} = \frac{1}{8\pi (Y^\dagger_{\nu}
Y^{}_{\nu})^{}_{II}} \sum^{}_{J \neq I} \left\{ {\rm Im}\left[(Y^*_{\nu})^{}_{\alpha I} (Y^{}_{\nu})^{}_{\alpha J}
(Y^\dagger_{\nu} Y^{}_{\nu})^{}_{IJ}\right] {\cal F} \left( \frac{M^2_J}{M^2_I} \right) \right. \nonumber \\
&& \hspace{1.cm}
+ \left. {\rm Im}\left[(Y^*_{\nu})^{}_{\alpha I} (Y^{}_{\nu})^{}_{\alpha J} (Y^\dagger_{\nu} Y^{}_{\nu})^*_{IJ}\right] {\cal G}  \left( \frac{M^2_J}{M^2_I} \right) \right\} \; ,
\label{2.10}
\end{eqnarray}
with ${\cal F}(x) = \sqrt{x} \{(2-x)/(1-x)+ (1+x) \ln [x/(1+x)] \}$ and ${\cal G}(x) = 1/(1-x)$.

\begin{figure*}
\centering
\includegraphics[width=5.0in]{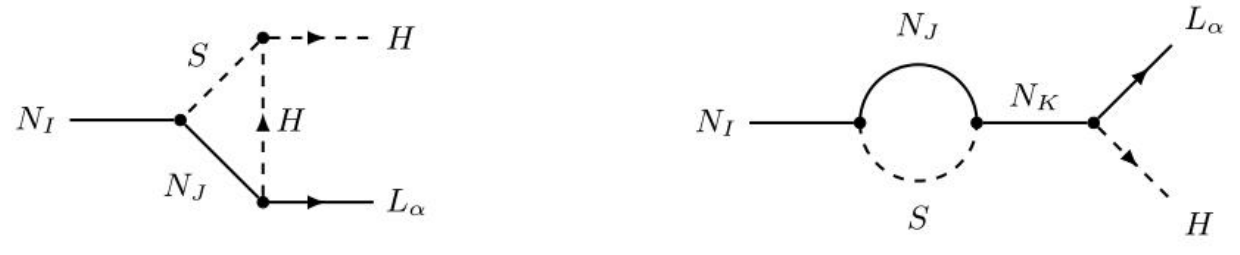}
\caption{ Scalar-mediated vertex and self-energy corrections to the decay $N_I\to L_\alpha H$.  }
\label{fig2}
\end{figure*}

In the model under consideration, the scalar interactions give rise to additional vertex and self-energy corrections to RHN decays, as shown in Figure~\ref{fig2}~\cite{LeDall:2014too,Alanne:2018brf}. The total flavored CP asymmetries can therefore be written as
\begin{equation}
\varepsilon_{I\alpha}
=\varepsilon_{I\alpha}^{0}
+\varepsilon_{I\alpha}^{v}
+\varepsilon_{I\alpha}^{s},
\label{2.11}
\end{equation}
where $\varepsilon_{I\alpha}^{v}$ and $\varepsilon_{I\alpha}^{s}$ denote the scalar-induced vertex and self-energy contributions, respectively. Their explicit expressions are given by
\begin{eqnarray}
&&\varepsilon^{v}_{I\alpha}=\sum_{J}\left(\frac{\text{Im}\left\{(Y^*_{\nu})^{}_{\alpha I} (Y^{}_{\nu})^{}_{\alpha J}\beta\alpha_{IJ}\right\}}{8\pi
(Y^\dagger_{\nu} Y^{}_{\nu})_{II}M_I}\mathcal{F}^v_{IJ,R}+\frac{\text{Im}\left\{(Y^*_{\nu})^{}_{\alpha I} (Y^{}_{\nu})^{}_{\alpha J}
\beta\alpha_ { IJ }
^*\right\}}{8\pi(Y^\dagger_{\nu} Y^{}_{\nu})_{II} M_I}\mathcal{F}^v_{IJ,L}\right),
\nonumber \\
&&\varepsilon^{s}_{I\alpha}=\sum_{J, K}\Bigg(\frac{\text{Im}\{(Y^*_{\nu})^{}_{\alpha I} (Y^{}_{\nu})^{}_{\alpha K}\alpha_{KJ}\alpha_{IJ}^*\}}{8\pi
(Y^\dagger_{\nu} Y^{}_{\nu})_{II}}\mathcal{F}^s_{IJK,RL}+\frac{\text{Im}\{(Y^*_{\nu})^{}_{\alpha I} (Y^{}_{\nu})^{}_{\alpha K}\alpha_{KJ}^*\alpha_{IJ}^*\}}{
8\pi(Y^\dagger_{\nu} Y^{}_{\nu})_{II}}\mathcal{F}^s_{IJK,LL}
\nonumber \\
 &&\hspace{2.0cm} +\frac{\text{Im}\{(Y^*_{\nu})^{}_{\alpha I} (Y^{}_{\nu})^{}_{\alpha K}\alpha_{KJ}\alpha_{IJ}\}}{
8\pi(Y^\dagger_{\nu} Y^{}_{\nu})_{II}}\mathcal{F}^s_{IJK,RR}+\frac{\text{Im}\{(Y^*_{\nu})^{}_{\alpha I} (Y^{}_{\nu})^{}_{\alpha K}\alpha_{KJ}^*\alpha_{IJ}\}}{
8\pi(Y^\dagger_{\nu} Y^{}_{\nu})_{II}}\mathcal{F}^s_{IJK,LR}\Bigg),
\label{2.12}
\end{eqnarray}
with
\begin{eqnarray}
&&\mathcal{F}^v_{IJ,L}=\left(-\sqrt{\delta^{}_{JI}}+r_{JI}\ln G\right),\quad\mathcal{F}^v_{IJ,R}=\left(-\sqrt{r_{JI}}\sqrt{\delta^{}_{JI}}+\sqrt{r^{}_{JI}}\ln G\right), \nonumber \\
&&\mathcal{F}^s_{IJK,LR}=\frac{\sqrt{\delta^{}_{JI}}}{2}\frac{\sqrt{\delta^{}_{JI}+4r^{}_{JI}}}{1-r^{}_{KI}}, \quad\mathcal{F}^s_{IJK,RR}=\sqrt { \delta^{}_{JI} }\frac{\sqrt{r^{}_{JI}}\sqrt{r_{KI}}}{1-r^{}_{KI}},  \nonumber \\
&&\mathcal{F}^s_{IJK,LL}=\sqrt{\delta^{}_{JI}}\frac{\sqrt{r^{}_{JI}}}{1-r^{}_{KI}}, \quad\mathcal{F}^s_{IJK,RL}=\frac{\sqrt{ \delta^{}_{JI} } } {2}\frac{\sqrt{r_{KI}}\sqrt{\delta^{}_{JI}+4r^{}_{JI}}}{1-r^{}_{KI}}, \nonumber \\
&& G=\frac{\sqrt{\delta^{}_{JI}+4r_{JI}\sigma_I+2\sigma_I}+\sqrt {\delta^{}_{JI}}}{\sqrt{\delta^{}_{JI}+4r_{JI}\sigma_I+2\sigma_I}-\sqrt{\delta^{}_{JI}}} \frac{\sqrt{\delta^{}_{JI}+4r_{JI}\sigma_I}-\sqrt{\delta^{}_{JI}}}{\sqrt{ \delta^{}_{JI}+4r_{JI}\sigma_I}+\sqrt{\delta^{}_{JI}}} , \nonumber \\
&& r^{}_{IJ}=\frac{M_I^2}{M_J^2},\quad\sigma_I=\frac{m_S^2}{M_I^2},\quad\delta^{}_{IJ} =(1-r^{}_{IJ}-\sigma_J)^2-4r^{}_{IJ}\sigma^{}_J \;.
\label{2.13}
\end{eqnarray}
Here $\beta$ is the dimensionful coupling of the trilinear interaction $\beta S|H|^2$ in the scalar potential, which is responsible for the vertex contribution shown in Figure~\ref{fig2}. It is worthwhile to note that the expressions for the vertex loop functions already incorporate the contributions from the three-body final states discussed in Ref.~\cite{LeDall:2014too}. Furthermore, owing to the kinematic condition $M_I>M_J+m_S$, only the decays of the two heavier RHNs $N_2$ and $N_3$ can receive the additional contributions to the CP asymmetries from the scalar interactions.

%%%%%%%%%%%%%%%%%%%%%% FIG 2%%%%%%%%%%%%%%%%%%%%%%
%%%%%%%%%%%%%%%%%%%%%%%%%%%%%%%%%%%%%%%%%%%%%%%%%%

At the TeV scale of interest here, all three charged-lepton Yukawa interactions are in thermal equilibrium and hence the flavor effects should be taken into account in leptogenesis~\cite{Abada,Nardi}. Accordingly, the Boltzmann equations in Ref.~\cite{LeDall:2014too} are generalized to include the flavor dependence of both the CP asymmetries and the washout effects. In addition to the conventional decay, inverse decay and scattering processes, the scalar-induced processes $N_I\leftrightarrow N_J S$, $N_I N_J\leftrightarrow HH$ and $N_I N_J\leftrightarrow SS$ are taken into account. In the following calculations, $Z^{\prime}$ is taken to be sufficiently heavy so that the processes mediated by it can be neglected. The Boltzmann equations governing the evolution of the RHN abundances $N_{N_I}$ and the flavored lepton asymmetries $N_\alpha$ take the form
\begin{eqnarray}
&& \frac{\mathrm{d}N_{N_I}}{\mathrm{d}z}
=-(D_I+S_I)\Delta_{N_I}
+\sum_{J<I}D_{IJ}(\Delta_{N_J}-\Delta_{N_I})
+\sum_{J>I}D_{JI}(\Delta_{N_J}-\Delta_{N_I})
\nonumber\\
&& \hspace{1.7cm} -\sum_{J=1}^{3}\Delta_{N_IN_J}
\left(
S_{N_IN_J\rightarrow HH}
+S_{N_IN_J\rightarrow SS}
\right)\;,
\nonumber\\
&& \frac{\mathrm{d}N_{\alpha}}{\mathrm{d}z}
=\sum_{I=1}^{3}\varepsilon_{I\alpha}
D_I\Delta_{N_I}-W_{\alpha}N_{\alpha}\;.
\label{2.14}
\end{eqnarray}
Here the temperature-dependent quantities are defined as
\begin{eqnarray}
&& \Delta_{N_I}(z)
=\frac{N_{N_I}(z)}{N_{N_I}^{\mathrm{eq}}(z)}-1\;,
\qquad
\Delta_{N_IN_J}(z)
=\frac{N_{N_I}N_{N_J}}
{N_{N_I}^{\mathrm{eq}}N_{N_J}^{\mathrm{eq}}}-1\;,
\nonumber\\
&& N_{N_I}^{\mathrm{eq}}(z)
=\frac{3z_I^2}{8}\mathcal{K}_2(z_I)\;,
\qquad D_I(z)=K_I\frac{z_I^2}{z}
\frac{\mathcal{K}_1(z_I)}{\mathcal{K}_2(z_I)}
N_{N_I}^{\mathrm{eq}}(z)\;,
\nonumber\\
&& D_{IJ}(z)=K_{IJ}\frac{z_I^2}{z}
\frac{\mathcal{K}_1(z_I)}{\mathcal{K}_2(z_I)}
N_{N_I}^{\mathrm{eq}}(z)\;,
\qquad
S_I(z)=\sum_{\alpha=e,\mu,\tau}
\left(2S^s_{I\alpha}+4S^t_{I\alpha}\right)\;,
\nonumber\\
&& W_\alpha(z)=\frac{1}{4}\sum_{I=1}^{3}
K_{I\alpha}\frac{z_I^4}{z}\mathcal{K}_1(z_I)
+\frac{4}{3}\sum_{I=1}^{3}
\left(\frac{N_{N_I}}{N_{N_I}^{\mathrm{eq}}}S^s_{I\alpha}
+2S^t_{I\alpha}\right)\;.
\label{2.15}
\end{eqnarray}
Here $\mathcal{K}_{1,2}$ are the modified Bessel functions of the second kind,
$z\equiv M_{\rm min}/T$ (with $M_{\rm min}=M_1$ for the model considered here)
is the dimensionless inverse temperature, and $z_I\equiv M_I/T$ corresponds to the $I$-th RHN. The decay parameters $K_I$ are defined as
\begin{eqnarray}
K_I \equiv \sum_{\alpha} K_{I\alpha} = \sum_{\alpha} \frac{\Gamma_{I\alpha}}{H(T=M_I)}\;,
\label{2.16}
\end{eqnarray}
where the decay width is given by $\Gamma_{I\alpha}=|(Y_{\nu})_{\alpha I}|^2 M_I/(8\pi)$, and $H(T)=1.66\sqrt{g_*}\,T^2/M_{\rm Pl}$ is the Hubble rate, with $g_*$ being the number of relativistic degrees of freedom and $M_{\rm Pl}=1.22\times10^{19}$ GeV the Planck mass. The decay parameters associated with the processes $N_I\to N_J S$ are similarly defined as
\begin{eqnarray}
K_{IJ}\equiv \frac{\Gamma(N_I\to N_J S)}{H(T=M_I)}\;,
\label{2.17}
\end{eqnarray}
with the corresponding decay widths given by
\begin{eqnarray}
&& \Gamma(N_I\to N_J S)=\frac{M_I}{16\pi}\sqrt{\delta_{JI}}\bigg[|\alpha_{IJ}|^2(1+r_{JI}-\sigma_I)+2\sqrt{r_{JI}}\,\mathrm{Re}(\alpha_{IJ}^2)\bigg]\;.
\label{2.18}
\end{eqnarray}
In Eq.~\eqref{2.15}, $S^s_{I\alpha}$ and $S^t_{I\alpha}$ denote the scattering functions for the conventional $\Delta L=1$ scattering processes involving the top quark in the $s$- and $t$-channels, respectively. The additional scalar-induced $\Delta L=1$ scattering processes are neglected in the present study, since numerical checks at representative parameter points indicate that their effects on the final baryon asymmetry are subdominant. The explicit expressions for the scattering functions appearing in the Boltzmann equations, together with the corresponding reduced cross sections, are collected in Appendix~\ref{app:scatterings}. By solving the above Boltzmann equations, one obtains the final lepton asymmetry $Y_{\rm L}=\sum_\alpha N_\alpha/(27\times7.04)$. The resulting baryon asymmetry is then given by $Y_{\rm B}=cY_{\rm L}$, where $c=-28/79$ is the sphaleron conversion factor.

\begin{figure*}
\centering
\includegraphics[width=6.5in]{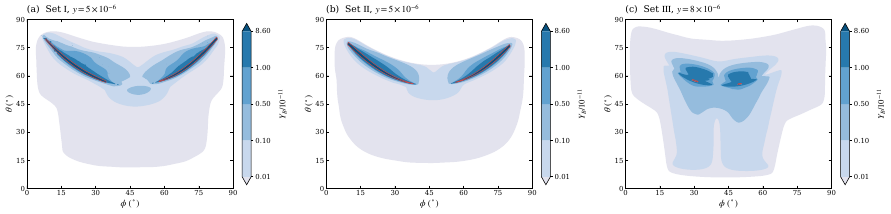}
\caption{For Sets I (a), II (b) and III (c) of neutrino parameters given in Table 1, the values of $Y^{}_{\rm B}$ as functions of $\theta$ and $\phi$ for some benchmark values of $y$ and the magnitude of the scalar couplings. The dark blue regions correspond to successful reproduction of the observed value of $Y^{}_{\rm B}$.}
\label{fig3}
\end{figure*}

We now turn to the numerical results. In Figure~\ref{fig3}, we show the values of $Y_{\rm B}$ as functions of $\theta$ and $\phi$ for the three representative sets of neutrino parameters given in Table~\ref{table1}. These results are obtained for $|h|=0.1$ and the benchmark values of $y$ indicated in the figure. The trilinear coupling $\beta$ is allowed to vary in the range $1$--$10^4~{\rm GeV}$. The scalar mass is taken to satisfy $m_S<\min(2M_1,M_{\rm max}-M_1)$, where $M_{\rm max}$ denotes the mass of the heaviest RHN included in the Boltzmann equations.\footnote{In our numerical analysis, we restrict ourselves to $M_2/M_1\leq3$ and neglect the evolution of the $N_3$ abundance for $M_3/M_2>3$.} The former upper bound forbids the decays $S\to N_I N_J$, while the latter ensures that at least one of the additional decay channels $N_I\to N_J S$ is kinematically allowed. Furthermore, to exclude the resonant regime, we impose $\Delta M/\Gamma>100$.

As can be seen from Figure~\ref{fig3}, the observed value of $Y_{\rm B}$ can be reproduced for all three sets of neutrino parameters, with the corresponding parameter regions indicated in dark blue. However, a comparison of Figures.~\ref{fig1} and~\ref{fig3} shows that successful leptogenesis favors a small relative mass splitting between $N_2$ and $N_3$ (i.e., $\Delta M_{32}/M_2\lesssim 0.05$).
This feature can be understood from the self-energy contributions to the CP asymmetries in Eqs.~(15) and~(16). For nearly degenerate $N_2$ and $N_3$, the factor $1/(1-r_{KI})$ with $(I,K)=(2,3)$ or $(3,2)$ is of order $M_2/(2\Delta M_{32})$ in magnitude, leading to an enhancement of the corresponding contributions even away from the resonant regime.
These results indicate that, although the symmetry-breaking scalar allows for successful thermal leptogenesis at the TeV scale while retaining the predictive power of the minimal model in the neutrino sector, a nearly degenerate pair of RHNs is still needed even away from the resonant regime within the parameter space explored. This motivates us to investigate whether successful low-scale leptogenesis can be achieved without requiring such a mass degeneracy in the more general gauged $U(1)_{L_\mu-L_\tau}$ model, in which the two texture zeros of the Majorana RHN mass matrix are lifted.

%%%%%%%%%%%%%%%%%%%%%% FIG 3%%%%%%%%%%%%%%%%%%%%%%
%%%%%%%%%%%%%%%%%%%%%%%%%%%%%%%%%%%%%%%%%%%%%%%%%%

\section{Leptogenesis in the more general gauged $U(1)_{L_\mu-L_\tau}$ model}

As shown in the previous section, successful low-scale leptogenesis in the minimal gauged $U(1)_{L_\mu-L_\tau}$ model still needs a nearly degenerate pair of RHNs even away from the resonant regime. In this section, we investigate whether such a mass degeneracy can be avoided in the more general gauged $U(1)_{L_\mu-L_\tau}$ model in which two symmetry-breaking scalars are introduced. In particular, we examine the respective roles of the two symmetry-breaking scalars in low-scale leptogenesis.

\subsection{The model}

In the more general gauged $U(1)_{L_\mu-L_\tau}$ model~\cite{Borah2020,Borah2021,Eijima2023}, the spontaneous breaking of the gauge symmetry is achieved by two SM singlet scalar fields $\sigma^{}_1$ and $\sigma^{}_2$ carrying charges of $+1$ and $+2$, respectively. In addition to the Yukawa interactions already present in the minimal model, the gauge symmetry allows $\sigma^{}_2$ to couple to $N^{}_\mu$ and $N^{}_\tau$. Accordingly, the relevant neutrino Yukawa interactions and Majorana mass terms are given by
\begin{align}
-\mathcal{L}_\nu={}&
\sum_{\alpha=e,\mu,\tau}y_\alpha\overline{L}_\alpha\widetilde{H}N_\alpha
+\frac{1}{2}M_{ee}\overline{N_e^c}N_e
+M_{\mu\tau}\overline{N_\mu^c}N_\tau
+h_{e\mu}\sigma_1^*\overline{N_e^c}N_\mu
+h_{e\tau}\sigma_1\overline{N_e^c}N_\tau
\nonumber\\
&+\frac{1}{2}h_{\mu\mu}\sigma_2^*\overline{N_\mu^c}N_\mu
+\frac{1}{2}h_{\tau\tau}\sigma_2\overline{N_\tau^c}N_\tau
+\mathrm{h.c.}\;.
\label{3.1}
\end{align}

After the spontaneous breaking of the $U(1)_{L_\mu-L_\tau}$ gauge symmetry, the scalar fields $\sigma^{}_i$ ($i=1,2$) can be expressed in terms of their VEVs $v^{}_{\sigma_i}$ and the CP-even and CP-odd components $S^{}_i$ and $A^{}_i$ as
\begin{equation}
\sigma^{}_i=v^{}_{\sigma_i}+\frac{S^{}_i+{\rm i}A^{}_i}{\sqrt{2}}\;.
\label{3.2}
\end{equation}
One linear combination of $A^{}_1$ and $A^{}_2$ is absorbed by the gauge boson $Z^\prime$, which acquires a mass $M^{}_{Z^\prime}=\sqrt{2}g^\prime\sqrt{v^2_{\sigma_1}+4v^2_{\sigma_2}}$, while the orthogonal combination corresponds to a physical CP-odd scalar $P$. After electroweak symmetry breaking, the Dirac neutrino mass matrix and the Majorana RHN mass matrix take the forms
\begin{equation}
M^{}_{\rm D}=v\begin{pmatrix}
y_e&0&0\\
0&y_\mu&0\\
0&0&y_\tau
\end{pmatrix},\qquad
M^{}_{\rm R}=\begin{pmatrix}
M_{ee}&h_{e\mu}v_{\sigma_1}&h_{e\tau}v_{\sigma_1}\\
h_{e\mu}v_{\sigma_1}&h_{\mu\mu}v_{\sigma_2}&M_{\mu\tau}\\
h_{e\tau}v_{\sigma_1}&M_{\mu\tau}&h_{\tau\tau}v_{\sigma_2}
\end{pmatrix}\;.
\label{3.3}
\end{equation}
As can be seen, the nonzero VEV of $\sigma^{}_2$ lifts the two texture zeros in the $(\mu,\mu)$ and $(\tau,\tau)$ entries of $M^{}_{\rm R}$ present in the minimal model. Consequently, $M^{}_{\rm R}$ can now take a general form, while $M^{}_{\rm D}$ remains diagonal. In this case, the lightest neutrino mass and the Dirac and Majorana CP phases are no longer determined by the neutrino mixing angles and mass-squared differences and can be taken as free parameters. As in the previous section, the three Dirac neutrino Yukawa couplings are parameterized in terms of $y$, $\theta$ and $\phi$ according to Eq.~\eqref{2.5}. For given values of these parameters and the light-neutrino parameters, $M^{}_{\rm R}$ can be reconstructed via the type-I seesaw relation in Eq.~\eqref{2.6}.

Nevertheless, the flavor structures of the Yukawa couplings of $\sigma^{}_1$ and $\sigma^{}_2$ to the RHNs are still dictated by their respective $U(1)_{L_\mu-L_\tau}$ charges. In the RHN mass basis, the coupling matrices $\alpha^{(1)}$ and $\alpha^{(2)}$ associated with the interactions $S^{}_1N^{}_IN^{}_J$ and $S^{}_2N^{}_IN^{}_J$ are respectively given by
\begin{equation}
\alpha^{(1)}=\frac{1}{\sqrt{2}}V^T
\begin{pmatrix}
0&h_{e\mu}&h_{e\tau}\\
h_{e\mu}&0&0\\
h_{e\tau}&0&0
\end{pmatrix}V,\qquad
\alpha^{(2)}=\frac{1}{\sqrt{2}}V^T
\begin{pmatrix}
0&0&0\\
0&h_{\mu\mu}&0\\
0&0&h_{\tau\tau}
\end{pmatrix}V\;.
\label{3.4}
\end{equation}
It is worth noting that, although $\sigma^{}_2$ contributes only to the diagonal entries of $M^{}_{\rm R}$ in the flavor basis, the coupling matrix $\alpha^{(2)}$ is in general non-diagonal in the RHN mass basis. Consequently, both $S^{}_1$ and $S^{}_2$ can open up additional decay channels $N^{}_I\to N^{}_J S^{}_i$ and give rise to additional contributions to the CP asymmetries in RHN decays. Since the two scalar fields generate different entries of $M^{}_{\rm R}$, their CP-even components exhibit distinct coupling structures to the RHNs. To illustrate their respective roles in low-scale leptogenesis, in the following subsection we consider separately the cases in which the scalar contributions are dominated by $S^{}_1$ and $S^{}_2$.

\subsection{Consequences for leptogenesis}

As discussed above, both $S^{}_1$ and $S^{}_2$ can play the role of $S$ in scalar-assisted leptogenesis. In general, these two scalars can mix with each other as well as with the SM Higgs boson. Their masses and trilinear couplings to the Higgs doublet are subject to both theoretical and experimental constraints. To examine these constraints, we first consider the most general renormalizable scalar potential consistent with the gauge symmetry~\cite{Eijima2023}
\begin{align}
V(H,\sigma_1,\sigma_2)={}&-\mu^2_H|H|^2-\mu^2_1|\sigma_1|^2-\mu^2_2|\sigma_2|^2
+\lambda_H|H|^4+\lambda_1|\sigma_1|^4+\lambda_2|\sigma_2|^4
\nonumber\\
&+\lambda_{H1}|H|^2|\sigma_1|^2+\lambda_{H2}|H|^2|\sigma_2|^2
+\lambda_{12}|\sigma_1|^2|\sigma_2|^2
\nonumber\\
&-\kappa(\sigma^*_2\sigma^2_1+\sigma_2\sigma^{*2}_1) \;,
\label{3.5}
\end{align}
where all the parameters are taken to be real and $\kappa$ is a trilinear coupling of mass dimension one. After electroweak symmetry breaking, the SM Higgs doublet can be written in the unitary gauge as
\begin{equation}
H=\begin{pmatrix}
0\\
v+\dfrac{h^{}_0}{\sqrt{2}}
\end{pmatrix}\;.
\label{3.6}
\end{equation}
With the help of the minimization conditions of the scalar potential, the mass-squared matrix of the CP-even scalars in the $(h^{}_0,S^{}_1,S^{}_2)$ basis takes the form
\begin{equation}
\mathcal{M}^2_{\rm even}=
\begin{pmatrix}
4\lambda_Hv^2&2\lambda_{H1}vv^{}_{\sigma_1}&2\lambda_{H2}vv^{}_{\sigma_2}\\
2\lambda_{H1}vv^{}_{\sigma_1}&4\lambda_1v^2_{\sigma_1}&2v^{}_{\sigma_1}(\lambda_{12}v^{}_{\sigma_2}-\kappa)\\
2\lambda_{H2}vv^{}_{\sigma_2}&2v^{}_{\sigma_1}(\lambda_{12}v^{}_{\sigma_2}-\kappa)&4\lambda_2v^2_{\sigma_2}+\dfrac{\kappa v^2_{\sigma_1}}{v^{}_{\sigma_2}}
\end{pmatrix} \;.
\label{3.7}
\end{equation}
The mass of the physical CP-odd scalar $P$ is given by  $m^2_P=\kappa(v^2_{\sigma_1}+4v^2_{\sigma_2})/v^{}_{\sigma_2}$.

In order to study separately the contributions of $S^{}_1$ and $S^{}_2$ to leptogenesis, we take $\lambda_{12}=\kappa/v^{}_{\sigma_2}$ so that there is no direct mixing between them at tree level. For $S^{}_i$-assisted leptogenesis ($i=1,2$), we further impose $\lambda_{Hj}=0$ ($j\neq i$) so that only $S^{}_i$ mixes with the SM Higgs boson. For definiteness, the masses of $S^{}_j$, $P$ and $Z^\prime$ are taken to be $m^{}_{S_j}=m^{}_P=M^{}_{Z^\prime}=M^{}_{\rm heavy}\equiv3M^{}_{\rm max}$, where $M^{}_{\rm max}$ has been defined in the previous section. With this choice, the additional decay channels $N^{}_I\to N^{}_J S^{}_j$, $N^{}_I\to N^{}_J P$ and $N^{}_I\to N^{}_J Z^\prime$ are kinematically forbidden for the RHNs included in the Boltzmann equations. The remaining contributions of these heavy particles to leptogenesis are neglected in the following calculations. Under the above assumptions, the parameters $\kappa$ and $\lambda_{12}$ can be expressed as
\begin{equation}
\kappa=\frac{M^2_{\rm heavy}v^{}_{\sigma_2}}{v^2_{\sigma_1}+4v^2_{\sigma_2}}\;,\qquad
\lambda_{12}=\frac{M^2_{\rm heavy}}{v^2_{\sigma_1}+4v^2_{\sigma_2}}\;.
\label{3.8}
\end{equation}
In addition, one has $\lambda_2=\lambda_{12}$ for $S^{}_1$-assisted leptogenesis and $\lambda_1=M^2_{\rm heavy}/(4v^2_{\sigma_1})$ for $S^{}_2$-assisted leptogenesis.

The remaining $2\times2$ mass-squared matrix in the $(h^{}_0,S^{}_i)$ basis can be diagonalized by an orthogonal transformation
\begin{equation}
\begin{pmatrix}
h^{}_0\\ S^{}_i
\end{pmatrix}
=
\begin{pmatrix}
\cos\theta^{}_{\rm HS}&\sin\theta^{}_{\rm HS}\\
-\sin\theta^{}_{\rm HS}&\cos\theta^{}_{\rm HS}
\end{pmatrix}
\begin{pmatrix}
h\\ S
\end{pmatrix}\;,
\label{3.9}
\end{equation}
where $h$ is identified with the observed Higgs boson of mass $m^{}_h\simeq125$ GeV and $S$ denotes the predominantly singlet scalar of mass $m^{}_S$. In terms of the two scalar masses and the mixing angle $\theta^{}_{\rm HS}$, the quartic couplings $\lambda_H$ and $\lambda_{Hi}$ are given by
\begin{align}
\lambda_H&=\frac{m^2_h\cos^2\theta^{}_{\rm HS}+m^2_S\sin^2\theta^{}_{\rm HS}}{4v^2}\;,
\nonumber\\
\lambda_{Hi}&=\frac{(m^2_S-m^2_h)\sin 2\theta^{}_{\rm HS}}{4vv^{}_{\sigma_i}}\;.
\label{3.10}
\end{align}
The corresponding expressions for $\lambda_1$ in the case of $S^{}_1$-assisted leptogenesis and $\lambda_2$ in the case of $S^{}_2$-assisted leptogenesis are respectively given by
\begin{align}
\lambda_1&=\frac{m^2_h\sin^2\theta^{}_{\rm HS}+m^2_S\cos^2\theta^{}_{\rm HS}}{4v^2_{\sigma_1}}\;,
\nonumber\\
\lambda_2&=\frac{m^2_h\sin^2\theta^{}_{\rm HS}+m^2_S\cos^2\theta^{}_{\rm HS}-\kappa v^2_{\sigma_1}/v^{}_{\sigma_2}}{4v^2_{\sigma_2}}\;.
\label{3.11}
\end{align}
Of particular relevance for leptogenesis is the trilinear coupling $\beta$ entering the vertex contributions to the CP asymmetries in RHN decays. In the present model, the Higgs portal interaction $\lambda_{Hi}|H|^2|\sigma_i|^2$ gives rise to the trilinear interaction $\beta S^{}_i|H|^2$ after $\sigma_i$ acquires a nonzero VEV, with
\begin{equation}
\beta=\sqrt{2}\lambda_{Hi}v^{}_{\sigma_i}=\frac{(m^2_S-m^2_h)\sin2\theta^{}_{\rm HS}}{2\sqrt{2}v}\;.
\label{3.12}
\end{equation}
It follows that the experimental constraints on the mixing between the SM Higgs boson and the singlet scalar can be directly translated into constraints on $\beta$ for a given value of $m^{}_S$.

Theoretical consistency imposes several constraints on the scalar potential. For the parameter settings considered here, the conditions $\lambda_H,\lambda_1,\lambda_2>0$ and $\lambda_{Hi}>-2\sqrt{\lambda_H\lambda_i}$ ensure that the potential is bounded from below. The magnitudes of the quartic couplings are further restricted by perturbativity and perturbative unitarity~\cite{Goodsell:2018tti}. In our numerical calculations, we adopt the conservative benchmark conditions that the magnitudes of all the quartic couplings be smaller than $3$. In addition to these theoretical conditions, experimental constraints from Higgs measurements further restrict the parameter space. The mixing between the observed Higgs boson and the singlet scalar is constrained by Higgs signal-strength data. In our numerical analysis, we impose $|\sin\theta^{}_{\rm HS}|<0.3$ as a benchmark constraint~\cite{Robens:2015gla,Ilnicka:2018def}.

\begin{figure*}
\centering
\includegraphics[width=6.5in]{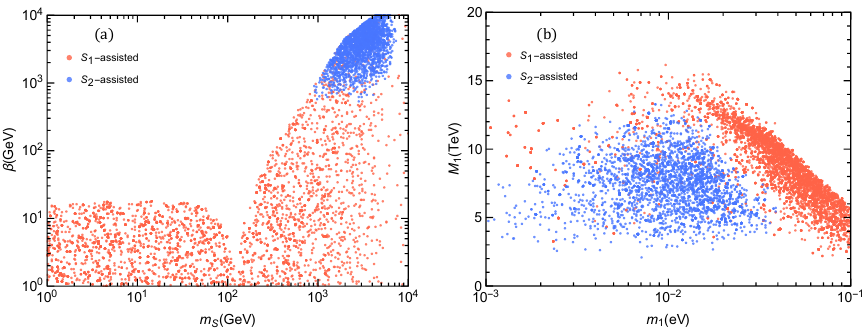}
\caption{
The allowed values of $\beta$ as a function of $m^{}_S$ (a) and those of $M^{}_1$ as a function of $m^{}_1$ (b) for successful $S^{}_1$-assisted (red) and $S^{}_2$-assisted (blue) leptogenesis.
}
\label{fig4}
\end{figure*}

We now proceed to the numerical study of leptogenesis. In order to investigate the possibility of realizing successful leptogenesis without requiring a highly degenerate RHN mass spectrum, we restrict ourselves to the parameter region with $\Delta M^{}_{21}/M^{}_1>0.1$ and $\Delta M^{}_{32}/M^{}_2>0.1$. For the light neutrinos, we consider the NO case and fix the neutrino mixing angles and mass-squared differences at their best-fit values. The lightest neutrino mass $m^{}_1$ is allowed to vary in the range $0.001$--$0.1$ eV and the three CP phases $\delta$, $\rho$ and $\sigma$ in the range $0$--$2\pi$. For illustration, we take $y=8\times10^{-6}$ and $|h|=0.1$. Taking into account the above constraints, in Figure~\ref{fig4} we show the allowed values of $\beta$ as a function of $m^{}_S$ (a) and those of $M^{}_1$ as a function of $m^{}_1$ (b) for successful $S^{}_1$- and $S^{}_2$-assisted leptogenesis.

As can be seen from Figure~\ref{fig4}(a), in the case of $S^{}_1$-assisted leptogenesis, the observed value of $Y^{}_{\rm B}$ can be successfully reproduced over a wide range of $m^{}_S$ and $\beta$, both of which can be as low as a few GeV. In contrast, for $S^{}_2$-assisted leptogenesis, the allowed values of $m^{}_S$ and $\beta$ are mainly concentrated around the TeV scale. Such a difference can be partly attributed to the additional restriction on $m^{}_S$ arising from the vacuum stability condition $\lambda_2>0$ in the case of $S^{}_2$-assisted leptogenesis, as can be seen from Eq.~\eqref{3.11}. Furthermore, the absence of viable points around $m^{}_S\simeq m^{}_h$ can be understood from Eq.~\eqref{3.12}, according to which the upper bound on $|\beta|$ imposed by the experimental constraint on the scalar mixing angle approaches zero as $m^{}_S$ approaches $m^{}_h$. It is also found that the decay channel $N^{}_2\to N^{}_1 S$ is kinematically allowed for most of the viable parameter points in both cases. Remarkably, as shown in Figure~\ref{fig4}(b), the observed baryon asymmetry can be reproduced for $M^{}_1$ as low as about $2$ TeV in both cases. This demonstrates that either of the two symmetry-breaking scalars can lead to successful thermal leptogenesis at the TeV scale without requiring a highly degenerate RHN mass spectrum.

\begin{figure*}
\centering
\includegraphics[width=4.5in]{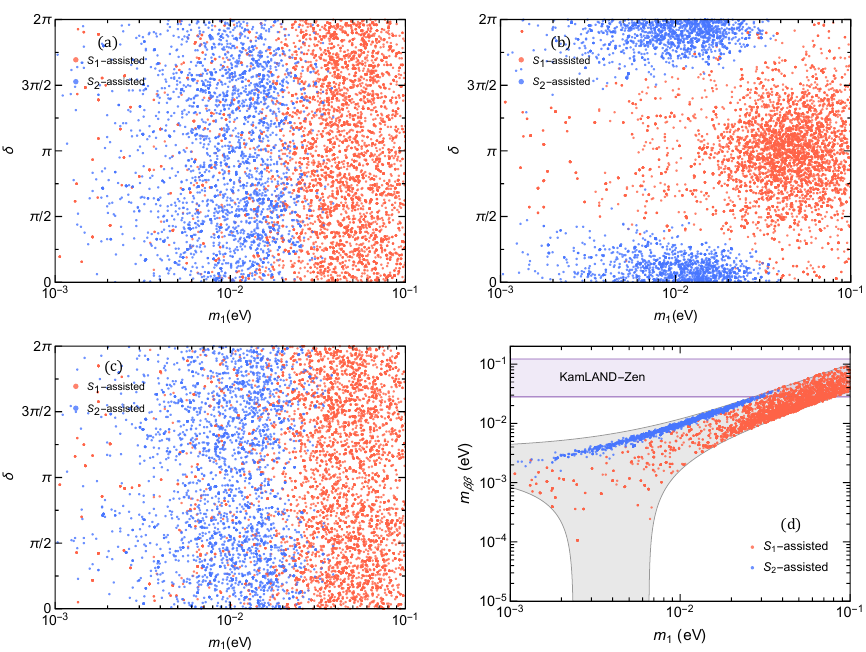}
\caption{
The allowed values of $\delta$ (a), $\rho$ (b), $\sigma$ (c) and $m_{\beta\beta}$ (d) as functions of $m^{}_1$ for successful $S^{}_1$-assisted (red) and $S^{}_2$-assisted (blue) leptogenesis. In panel (d), the gray region corresponds to the allowed range of $m_{\beta\beta}$ for NO with freely varying CP phases, while the purple band indicates the range of upper limits on $m_{\beta\beta}$ from the KamLAND-Zen experiment~\cite{KamLANDZen2025}.}
\label{fig5}
\end{figure*}

In Figure~\ref{fig5}, we further show the allowed values of the three CP phases $\delta$, $\rho$ and $\sigma$ as well as the effective Majorana neutrino mass $m_{\beta\beta}$ as functions of $m^{}_1$ for successful leptogenesis in the above two cases. As can be seen from Figure~\ref{fig5}(a)--(c), the most pronounced difference between the two cases lies in the allowed values of the Majorana CP phase $\rho$. In particular, successful $S^{}_2$-assisted leptogenesis favors values of $\rho$ close to $0$ or $2\pi$, especially for relatively large $m^{}_1$. Such a difference is also reflected in the allowed values of $m_{\beta\beta}$, as shown in Figure~\ref{fig5}(d), where the gray region corresponds to the allowed range of $m_{\beta\beta}$ for NO with the three CP phases varying freely. For $S^{}_1$-assisted leptogenesis, $m_{\beta\beta}$ can vary over a wide range, with values as small as $10^{-4}$ eV. In contrast, for $S^{}_2$-assisted leptogenesis, the allowed values of $m_{\beta\beta}$ are concentrated in a narrow band which gradually approaches the upper boundary of the gray region with increasing $m^{}_1$.

%%%%%%%%%%%%%%%%%%%%%% FIG 4%%%%%%%%%%%%%%%%%%%%%%
%%%%%%%%%%%%%%%%%%%%%%%%%%%%%%%%%%%%%%%%%%%%%%%%%%

%%%%%%%%%%%%%%%%%%%%%% FIG 5%%%%%%%%%%%%%%%%%%%%%%
%%%%%%%%%%%%%%%%%%%%%%%%%%%%%%%%%%%%%%%%%%%%%%%%%%

\section{Summary}

The gauged $U(1)_{L_\mu-L_\tau}$ model provides an attractive framework for understanding the observed pattern of neutrino masses and mixing and has rich phenomenological implications at low energy scales. It is thus of particular interest to investigate whether successful leptogenesis can also be realized at low energy scales in this model. However, conventional thermal leptogenesis with a hierarchical RHN mass spectrum generally requires a high RHN mass scale. Resonant enhancement offers a possibility of lowering the scale of leptogenesis, but achieving the required degree of RHN mass degeneracy may involve considerable fine-tuning of the parameters of the Majorana RHN mass matrix.

We note that the gauged $U(1)_{L_\mu-L_\tau}$ model itself provides a natural realization of scalar-assisted low-scale leptogenesis. In the type-I seesaw realization of this model, the scalar fields responsible for the spontaneous breaking of the gauge symmetry play an essential role in accommodating the observed neutrino masses and mixing. The same Yukawa interactions that contribute to the generation of the Majorana RHN mass matrix also open up additional RHN decay channels and provide new sources of CP violation at the one-loop level. In this paper, we have investigated the possibility of realizing scalar-assisted thermal leptogenesis at the TeV scale in both the minimal and the more general gauged $U(1)_{L_\mu-L_\tau}$ models, with particular emphasis on the implications of the neutrino mass structure for leptogenesis.

For the minimal model, we have found that the additional contributions from the symmetry-breaking scalar allow for successful thermal leptogenesis at the TeV scale while retaining the predictive power of the model in the neutrino sector. Nevertheless, even away from the resonant regime, successful leptogenesis still needs a nearly degenerate pair of RHNs within the parameter space explored.

In the more general model, the restrictions on the neutrino mass structure are considerably relaxed. In view of the distinct coupling structures of the two CP-even scalar components $S^{}_1$ and $S^{}_2$ to the RHNs, we have investigated their respective contributions to leptogenesis. We have found that the parameter regions favored by successful leptogenesis exhibit quite different features in the two cases. For $S^{}_1$-assisted leptogenesis, both the scalar mass and its trilinear coupling to the Higgs doublet can vary over several orders of magnitude, while for $S^{}_2$-assisted leptogenesis their allowed values are mainly concentrated around the TeV scale. Remarkably, in both cases, successful thermal leptogenesis can be achieved with a lightest RHN mass as low as $2~{\rm TeV}$ without requiring a highly degenerate RHN mass spectrum.

\appendix
\section{Scattering functions and reduced cross sections}
\label{app:scatterings}

In this appendix, we give the explicit expressions for the scattering functions appearing in the Boltzmann equations and the corresponding reduced cross sections. For a scattering process $ab\to cd$, the scattering function is given by~\cite{LeDall:2014too}
\begin{eqnarray}
S_{ab\to cd}(z)=\frac{M_1}{64\pi^2 H(T=M_1)}\int_{w_{\rm min}}^\infty {\rm d}w\sqrt{w}\mathcal{K}_1(\sqrt{w})\widehat{\sigma}_{ab\to cd}\left(\frac{wM_1^2}{z^2}\right),
\label{A1}
\end{eqnarray}
where $w=s/T^2$, $w_{\rm min}=s_{\rm min}/T^2$ and $s_{\rm min}=(m_a+m_b)^2$, with $s$ being the squared center-of-mass energy.

For the conventional $\Delta L=1$ scattering processes involving the top quark, namely $N_IL_\alpha\to Q\overline{t}$ in the $s$-channel and $N_I\overline{t}\to L_\alpha\overline{Q}$ and $N_IQ\to L_\alpha t$ in the $t$-channel, the corresponding reduced cross sections are given by~\cite{Lreview2,LeDall:2014too}
\begin{eqnarray}
\widehat{\sigma}^s_{I\alpha}(s)&=&\frac{3|(Y_\nu)_{\alpha I}|^2m_t^2}{8\pi v^2}\frac{(s-M_I^2)^2}{s^2},
\nonumber\\
\widehat{\sigma}^t_{I\alpha}(s)&=&\frac{3|(Y_\nu)_{\alpha I}|^2m_t^2}{8\pi v^2}\frac{s-M_I^2}{s}
\nonumber\\
&&\times\left[\frac{s-2M_I^2+2m_H^2}{s-M_I^2+m_H^2}+\frac{M_I^2-2m_H^2}{s-M_I^2}\ln\left(\frac{s-M_I^2+m_H^2}{m_H^2}\right)\right],
\label{A2}
\end{eqnarray}
where $Q$ denotes the third-generation left-handed quark doublet and $m_t$ is the top-quark mass. The Higgs mass parameter $m_H$ is taken to be $m_H/M_I=10^{-5}$ as an infrared regulator for the $t$-channel processes.

For the scalar-induced $\Delta N=2$ scattering processes, we first consider $N_IN_J\to HH$ mediated by $S$. Neglecting the Higgs mass and taking into account the complex nature of the couplings $\alpha_{IJ}$, we obtain
\begin{eqnarray}
\widehat{\sigma}_{N_IN_J\to HH}(s)=\frac{\beta^2\sqrt{\delta(s,M_I,M_J)}}{8\pi s(s-m_S^2)^2}\left[(s-M_I^2-M_J^2)|\alpha_{IJ}|^2-2M_IM_J{\rm Re}(\alpha_{IJ}^2)\right],
\label{A3}
\end{eqnarray}
where $\delta(s,m_a,m_b)=(s-m_a^2-m_b^2)^2-4m_a^2m_b^2$.

For the scattering process $N_IN_J\to SS$, the reduced cross section receives contributions from the $s$-channel exchange of $S$, the $t$- and $u$-channel exchanges of the RHNs, and the interference between these channels. Since the two scalars in the final state are identical, we have $\widehat{\sigma}_t=\widehat{\sigma}_u$ and $\widehat{\sigma}_{st}=\widehat{\sigma}_{su}$. Thus, the total reduced cross section can be expressed as
\begin{eqnarray}
\widehat{\sigma}_{N_IN_J\to SS}(s)=\widehat{\sigma}_s+2\widehat{\sigma}_t+2\widehat{\sigma}_{st}+\widehat{\sigma}_{tu},
\label{A4}
\end{eqnarray}
The $s$-channel contribution is given by
\begin{eqnarray}
\widehat{\sigma}_s=\frac{g_{SSS}^2\Delta_t}{16\pi s(s-m_S^2)^2}\left[(s-M_I^2-M_J^2)|\alpha_{IJ}|^2-2M_IM_J{\rm Re}(\alpha_{IJ}^2)\right],
\label{A5}
\end{eqnarray}
where $g_{SSS}$ denotes the trilinear scalar coupling associated with the term $g_{SSS}S^3/3!$ in the scalar potential and $\Delta_t=\sqrt{\delta(s,M_I,M_J)\delta(s,m_S,m_S)}/s$. For the $t$-channel contribution, we obtain
\begin{eqnarray}
\widehat{\sigma}_t&=&\frac{1}{16\pi s}\sum_{K,L=1}^3\Bigg[-\Delta_t{\rm Re}(\alpha_{IK}\alpha_{IL}^*\alpha_{JK}^*\alpha_{JL})
+\frac{A_{KL}(M_K^2)L(M_K^2)-A_{KL}(M_L^2)L(M_L^2)}{M_K^2-M_L^2}\Bigg],
\label{A6}
\end{eqnarray}
where
\begin{eqnarray}
L(x)=\ln\left(\frac{\Omega-2x-\Delta_t}{\Omega-2x+\Delta_t}\right),\qquad
\Omega=M_I^2+M_J^2+2m_S^2-s,
\label{A7}
\end{eqnarray}
and
\begin{eqnarray}
A_{KL}(x)&=&2M_IM_J{\rm Re}\left[M_KM_L\alpha_{IK}\alpha_{IL}\alpha_{JK}\alpha_{JL}
+x\alpha_{IK}^*\alpha_{IL}^*\alpha_{JK}\alpha_{JL}\right]
\nonumber\\
&&+M_J(M_I^2+x-m_S^2)
{\rm Re}\left[\alpha_{JK}\alpha_{JL}(M_K\alpha_{IK}\alpha_{IL}^*+M_L\alpha_{IK}^*\alpha_{IL})\right]
\nonumber\\
&&+M_I(M_J^2+x-m_S^2)
{\rm Re}\left[\alpha_{JK}^*\alpha_{JL}(M_K\alpha_{IK}^*\alpha_{IL}^*+M_L\alpha_{IK}\alpha_{IL})\right]
\nonumber\\
&&+M_KM_L(M_I^2+M_J^2-s){\rm Re}(\alpha_{IK}^*\alpha_{IL}\alpha_{JK}^*\alpha_{JL})
\nonumber\\
&&+\left[M_I^2M_J^2+x(x+s)+m_S^4-m_S^2(M_I^2+M_J^2+2x)\right]
{\rm Re}(\alpha_{IK}\alpha_{IL}^*\alpha_{JK}^*\alpha_{JL}).
\label{A8}
\end{eqnarray}
The interference between the $s$- and $t$-channels is given by
\begin{eqnarray}
\widehat{\sigma}_{st}&=&\frac{g_{SSS}}{8\pi s(s-m_S^2)}\sum_{K=1}^3
\Bigg\{-\Delta_t{\rm Re}\left[\alpha_{IJ}(M_I\alpha_{IK}\alpha_{JK}^*+M_J\alpha_{IK}^*\alpha_{JK})\right]
\nonumber\\
&&+L(M_K^2)\Big[2M_IM_JM_K{\rm Re}(\alpha_{IJ}\alpha_{IK}\alpha_{JK})
+M_K(M_I^2+M_J^2-s){\rm Re}(\alpha_{IJ}^*\alpha_{IK}\alpha_{JK})
\nonumber\\
&&+M_J(M_I^2+M_K^2-m_S^2){\rm Re}(\alpha_{IJ}\alpha_{IK}^*\alpha_{JK})
+M_I(M_J^2+M_K^2-m_S^2){\rm Re}(\alpha_{IJ}^*\alpha_{IK}^*\alpha_{JK})\Big]\Bigg\}.
\label{A9}
\end{eqnarray}
Similarly, for the interference between the $t$- and $u$-channels, we have
\begin{eqnarray}
\widehat{\sigma}_{tu}&=&\frac{1}{8\pi s}\sum_{K,L=1}^3\left[-\Delta_t{\rm Re}(\alpha_{IK}\alpha_{IL}^*\alpha_{JK}^*\alpha_{JL})
+\frac{2B_{KL}L(M_K^2)}{\Omega-M_K^2-M_L^2}\right],
\label{A10}
\end{eqnarray}
where
\begin{eqnarray}
B_{KL}&=&M_IM_J{\rm Re}\left[\alpha_{JK}\alpha_{JL}\left(2M_KM_L\alpha_{IK}\alpha_{IL}
+(M_I^2+M_J^2-2m_S^2)\alpha_{IK}^*\alpha_{IL}^*\right)\right]
\nonumber\\
&&+M_J{\rm Re}\Big[\alpha_{JK}\alpha_{JL}\Big(M_K(\Omega+M_I^2-M_K^2-m_S^2)\alpha_{IK}\alpha_{IL}^*
+M_L(M_I^2+M_K^2-m_S^2)\alpha_{IK}^*\alpha_{IL}\Big)\Big]
\nonumber\\
&&+M_I{\rm Re}\Big[\alpha_{JK}^*\alpha_{JL}\Big(M_K(\Omega+M_J^2-M_K^2-m_S^2)\alpha_{IK}^*\alpha_{IL}^*
+M_L(M_J^2+M_K^2-m_S^2)\alpha_{IK}\alpha_{IL}\Big)\Big]
\nonumber\\
&&+M_KM_L(M_I^2+M_J^2-s){\rm Re}(\alpha_{IK}^*\alpha_{IL}\alpha_{JK}^*\alpha_{JL})
\nonumber\\
&&+\left[M_I^2M_J^2-m_S^4-M_K^2(M_K^2-M_I^2-M_J^2-2m_S^2+s)\right]
{\rm Re}(\alpha_{IK}\alpha_{IL}^*\alpha_{JK}^*\alpha_{JL}).
\label{A11}
\end{eqnarray}

\vspace{0.5cm}

\underline{Acknowledgments} \vspace{0.2cm}

This work was supported in part by the National Natural Science Foundation of China under Grant Nos.~12475112 and 12447101, Liaoning Revitalization Talents Program under Grant No.~XLYC2403152. We would like to thank Professor Jiang-Hao Yu for drawing our attention to this class of models.

\end{document}